# Enhancing Data Preprocessing Layer for Power Transformer Fault Diagnosis Using DGA Combining Fuzzy Logic and Duval Triangle 1

Kim Anh Nguyen*
The University of Danang - University of Science and Technology
Da Nang, Vietnam
https://orcid.org/0000-0003-3408-847X
*Corresponding author

Huy Hoang Le
Faculty of Electrical Engineering
The University of Danang - University of Science and Technology
Da Nang, Vietnam
105200406@sv1.dut.udn.vn

Ba Tu Phung
Faculty of Electrical Engineering
The University of Danang - University of Science and Technology
Da Nang, Vietnam
105200478@sv1.dut.udn.vn

Huy Vu Tran
Faculty of Electrical Engineering
The University of Danang - University of Science and Technology
Da Nang, Vietnam
thvu@ncs.dut.udn.vn

***Abstract*— The Duval Triangle 1 method, when combined with fuzzy logic, has been widely utilized in the diagnostics of power transformer faults due to its straightforwardness and interpretability. Nevertheless, the conventional approach is fundamentally constrained by its dependence on only three gas components—methane ($CH_4$), acetylene ($C_2H_2$), and ethylene ($C_2H_4$)—which limits its diagnostic capability in situations where other gases such as hydrogen ($H_2$) and ethane ($C_2H_6$) are crucial. To overcome these limitations, this study introduces two significant enhancements. Firstly, a refined fuzzy logic framework is developed to address zone boundary ambiguities within the Duval Triangle, thereby enhancing classification precision and achieving a diagnostic accuracy of 90%. Secondly, a data preprocessing layer is incorporated, facilitating the analysis of a more comprehensive set of input gases (%$CH_4$, %$C_2H_2$, %$C_2H_4$, %$H_2$, and %$C_2H_6$). This layer performs normalization, outlier detection, and dimensionality adjustment, further elevating diagnostic performance to 97.1%. The proposed improvements are validated using real-world datasets, demonstrating substantial gains in both accuracy and robustness. The results underscore the synergistic advantage of integrating fuzzy logic inference with intelligent data preprocessing, offering a scalable and reliable solution for contemporary transformer condition monitoring.**

***Keywords—dissolved gas analysis, power transformer fault diagnostic, Duval triangle method, fuzzy logic, data processing***

## I. Introduction

Transformer fault diagnostics play a crucial role in maintaining the reliability and longevity of electrical power systems. One of the most widely used techniques for fault diagnosis is the dissolved gas analysis (DGA), which involves analyzing the gases generated in transformer oil to identify potential faults. The Duval triangle 1 method (DTM) has been traditionally employed for interpreting these gases, providing a simple and effective tool for identifying faults based on the percentage of specific gases such as $CH_4$, $C_2H_2$, and $C_2H_4$ [1,6]. However, the method has limitations, especially when other gases, such as $H_2$ and $C_2H_6$, become more prevalent in the transformer oil [2,5].

The traditional DTM is also constrained by its inability to handle complex datasets effectively, often struggling with boundary ambiguities and less accurate diagnoses when dealing with data from transformers with varied gas compositions [3,4]. To address these limitations, fuzzy logic has been integrated into transformer fault diagnostics, offering a more flexible and accurate approach to classifying faults [7,8]. Furthermore, data preprocessing techniques such as normalization, outlier detection, and dimensionality reduction can significantly improve the performance of these diagnostic systems by ensuring the quality of the input data [9,10].

This study aims to enhance the performance of the fuzzy logic and the Duval triangle 1 method (denoted FL—DTM) by incorporating a data preprocessing layer. The proposed methodology addresses the boundary ambiguities of traditional DTM and improves fault classification accuracy, especially when dealing with datasets containing a broader range of dissolved gases. Through these improvements, the accuracy of fault diagnosis can be increased from 90% using fuzzy logic alone to 97.1% with the addition of a preprocessing layer, offering a more robust and reliable solution for transformer condition monitoring.

## II. Proposed Methodology

The proposed methodology aims to enhance transformer fault diagnostics by integrating the conventional Duval triangle 1 method with fuzzy logic and a robust data preprocessing layer called data preprocessed fuzzy logic—Duval triangle 1 method (DPFD). This approach addresses the limitations of traditional methods, particularly in addressing complex gas compositions and boundary ambiguities.

### *A. Dissolved Gas Analysis and Traditional Duval Triangle 1 Method*

DGA is a widely utilized technique for assessing the condition of oil—immersed transformers through the analysis of concentrations of key gases dissolved in the transformer oil [2,5]. These gases are generated as byproducts of thermal and electrical faults within the transformer [4]. The conventional Duval triangle 1 method simplifies fault diagnostics by focusing on three specific gas percentages: methane ($CH_4$), acetylene ($C_2H_2$), and ethylene ($C_2H_4$) [6]. By plotting these gas concentrations on a triangular coordinate system, as presented in Fig. 1, the method identifies fault types based on predefined regions corresponding to various failure modes, including partial discharge (PD), thermal faults (T1—T3), and electrical faults (D1—D2) [6,10]. While the Duval triangle 1 method demonstrates efficacy in numerous cases, its reliance on only three gas percentages constrains its diagnostic scope. Scenarios in which other gases, such as hydrogen ($H_2$) and ethane ($C_2H_6$), play a significant role may result in misclassifications [3,9]. Furthermore, the distinct boundaries of the fault regions can lead to ambiguity for data points in proximity to the edges, thereby reducing diagnostic reliability [7].

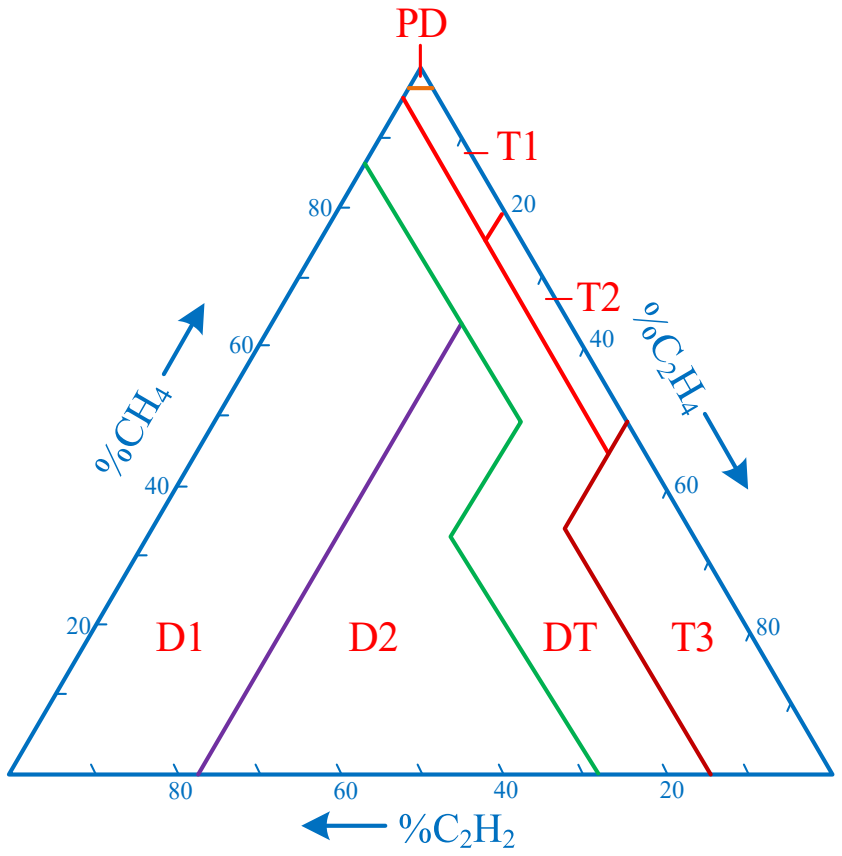

Fig. 1. Duval's triangular coordinate system.

### *B. Data Preprocessing Layer*

To address the limitations of the traditional Duval Triangle 1 method, a data preprocessing layer is implemented to enhance the quality and consistency of input data. This layer is particularly crucial when analyzing datasets involving five key gas percentages: $CH_4$, $C_2H_2$, $C_2H_4$, $H_2$, and $C_2H_6$. The preprocessing layer comprises the following steps, as presented in Fig. 2.

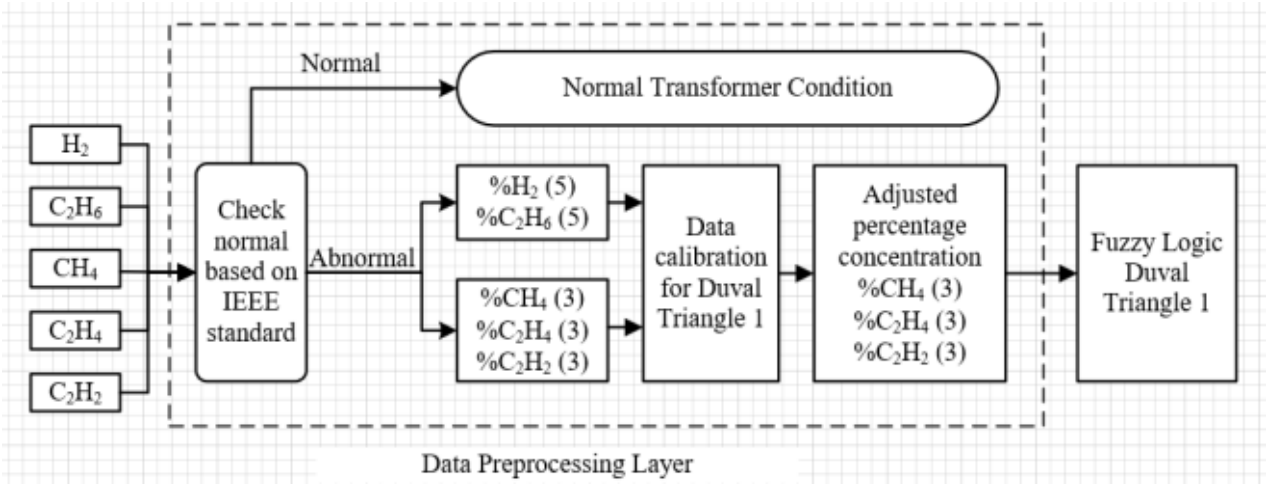

Fig. 2. Data preprocessing layer's architecture.

Initial Condition Assessment: The system initially evaluates the transformer's condition based on the IEEE — 2019 standard [2]. If the result indicates a normal condition, the transformer is classified as healthy, and no further processing is necessary. If a fault is detected, the process proceeds to the subsequent step.

*1) Gas percentage calculation:* Let %X be the percentage of gas X. The preprocessing layer calculates the gas percentages in two stages: For five gases (5): %$H_2$ and %$C_2H_6$. For three gases (3): %$CH_4$, %$C_2H_4$, and %$C_2H_2$. This ensures accurate categorization and prioritization of gases based on their diagnostic relevance.

*2) Data processing:* The calculated gas percentages undergo processing through a data calibration block. This block's mechanism involves the transformation of input percentages from five gases into optimized percentages for the three gases corresponding to the inputs of the DTM. Fig. 3 illustrates the algorithmic architecture of this data calibration block. As depicted, additional conditions derived from extensive studies on operational real — world data [11] have been incorporated to adjust the percentages of the three input gases. These adjustments address the limitations of the Duval triangle method. For instance, the absence of %$H_2$, which is crucial for diagnosing PD faults, and %$C_2H_6$, which primarily indicates thermal faults, frequently results in misdiagnosis when %$H_2$ or %$C_2H_6$ concentrations are elevated in DGA samples. Through the integration of these additional conditions, the preprocessing layer enhances the accuracy of the fault diagnosis process.

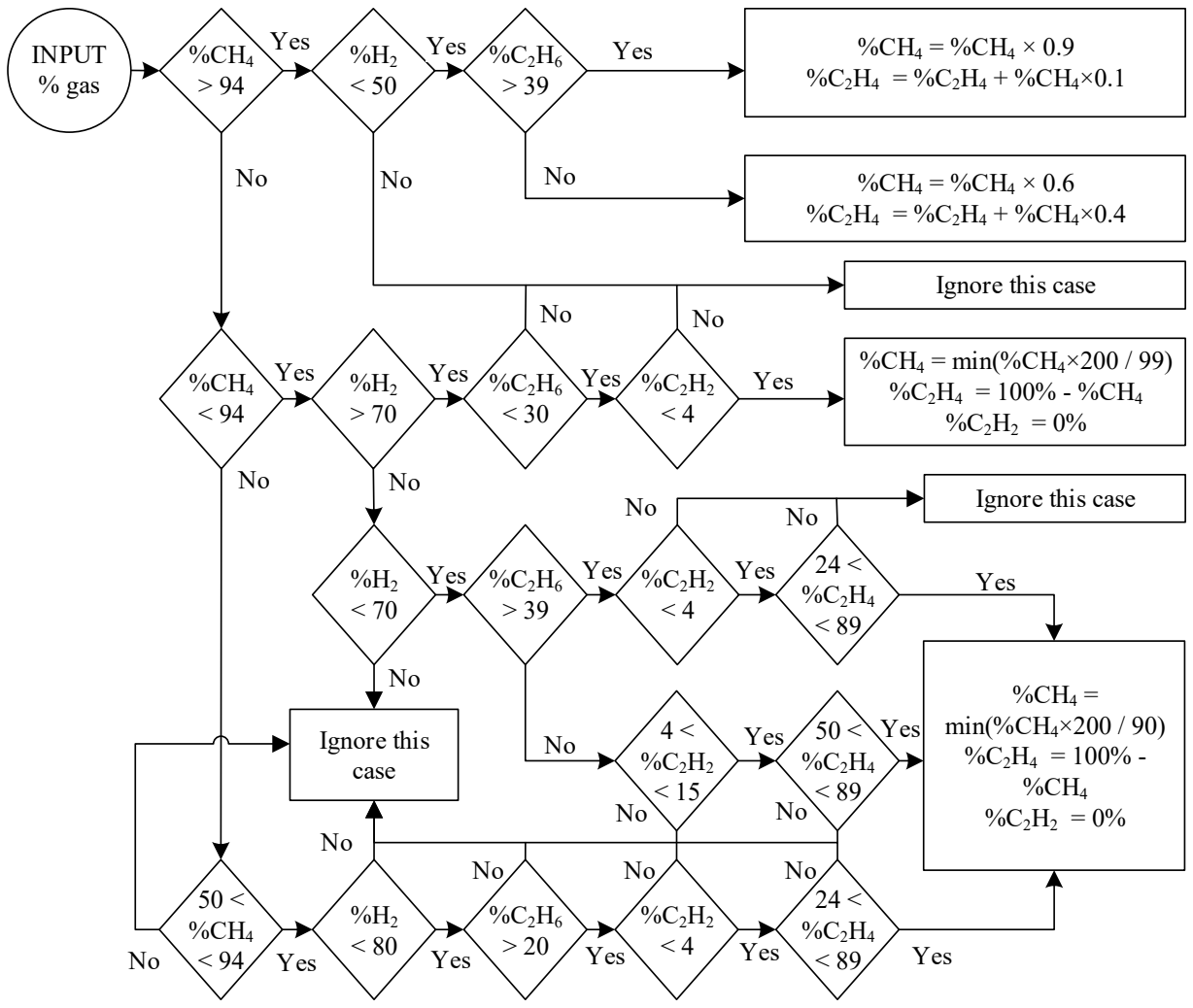

Fig. 3. Data calibration block's flowchart.

*3) Optimized output:* The output of the preprocessing block yields optimized gas percentages for %$CH_4$, %$C_2H_4$, and %$C_2H_2$. These adjusted values serve as inputs for the Duval triangle 1 method, enhancing the accuracy and reliability of fault classification. By implementing this structured preprocessing workflow, the proposed methodology ensures that the input data is both accurate and optimized for subsequent diagnostic analysis.

### C. Integrating Fuzzy Logic and Duval Triangle 1 Method

The integration of fuzzy logic with the Duval triangle 1 method (FL—DTM) provides a robust approach to diagnosing transformer faults by addressing the inherent uncertainties in dissolved gas analysis (DGA). The system's output membership function D, defined within a range of 0 to 10, is categorized into fault types from F1 (partial discharge) to F5 (arcing), as presented in Table I [6,7].

TABLE I. FAULT CODE FOR OUTPUT MEMBERSHIP FUNCTION OF FL—DTM

| Fault DTM method | FL DTM | Output |
| --- | --- | --- |
| Partial Discharges (PD) | PD (F1) | $0 < D \leq 2$ |
| Thermal faults, T < 300°C (T1) | Low thermal (F2) | $2 < D \leq 4$ |
| Thermal faults, 300°C < T < 700°C (T2) | High thermal (F3) | $4 < D \leq 6$ |
| Thermal faults, T > 700°C (T3) | | |
| Mixture of thermal and electrical faults (DT) | DT (F4) | $6 < D \leq 8$ |
| Discharges of low energy (D1) | Arcing (F5) | $8 < D < 10$ |
| Discharges of high energy (D2) | | |

The architecture of the FL—DTM system is illustrated in Fig. 4. It employs a multiple—input single—output (MISO) configuration, where the inputs comprise three optimized gas ratios—%$CH_4$, %$C_2H_4$, and %$C_2H_2$—derived from a preprocessing layer designed to refine raw DGA data [2,8]. The output D represents the diagnostic result based on the Duval Triangle 1 zones, enhanced with fuzzy logic reasoning. The fuzzy inference system incorporates 21 rules (as shown in Fig. 5), constructed using expert knowledge and historical fault datasets [3,9,11]. The Mamdani inference method is utilized to model the relationships between input gas ratios and fault categories, while the centroid method is employed for defuzzification, ensuring accurate and interpretable results. This integration effectively enhances diagnostic accuracy by combining the precision of the Duval triangle method with the flexibility of fuzzy logic to address overlapping and uncertain data points.

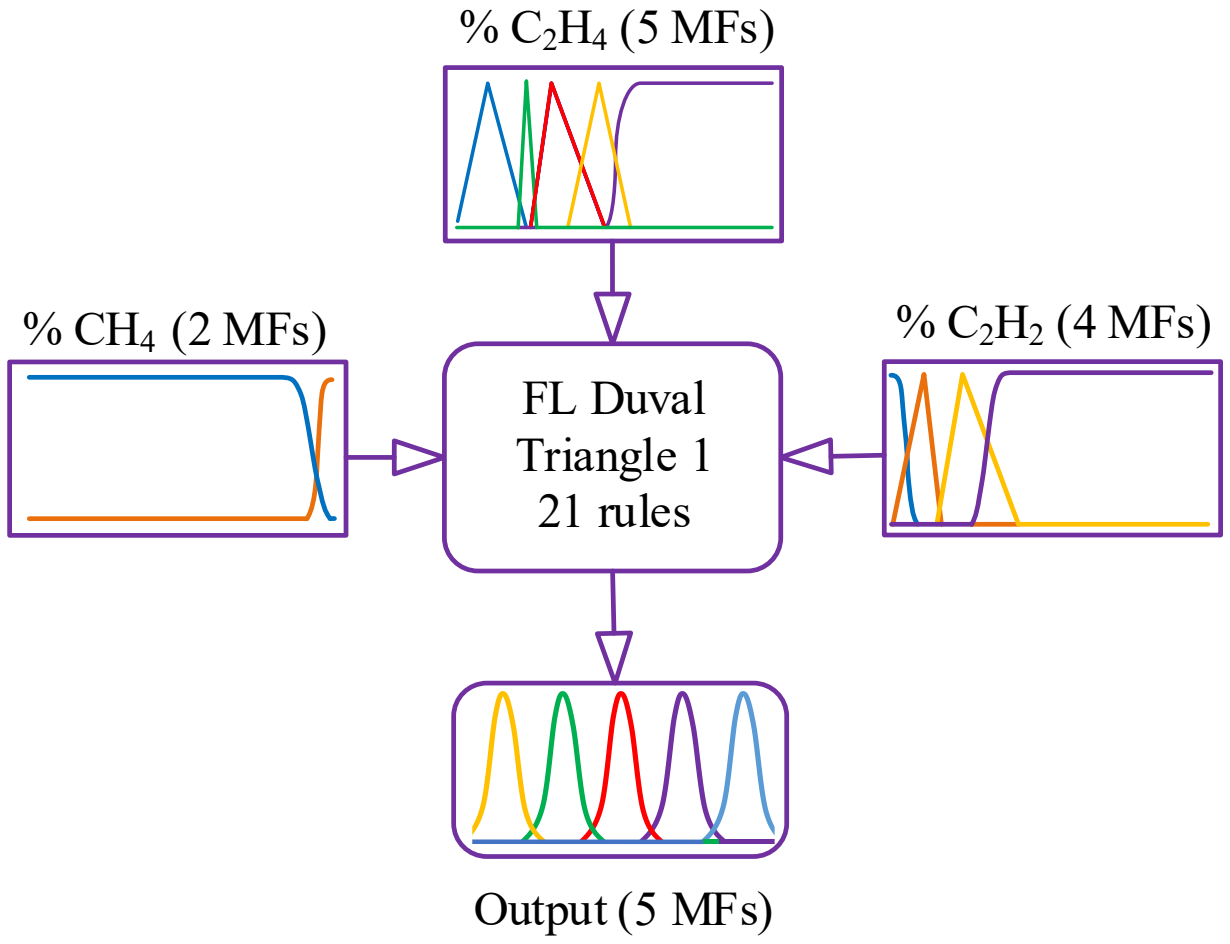

Fig. 4. FL—DTM system's architecture.

The centroid defuzzification method is employed to compute a crisp output by determining the center of gravity of the aggregated fuzzy set. Let $D_{output}$ be the defuzzied diagnostic output. Then $D_{output}$ is defined as follows:

$$D_{output} = \frac{\int \mu_{output}(x).xdx}{\int \mu_{output}(x)dx} \tag{1}$$

Where $\mu_{output}(x)$ represents the aggregated membership function of the output variable, and $x$ represents the continuous range of possible output values.

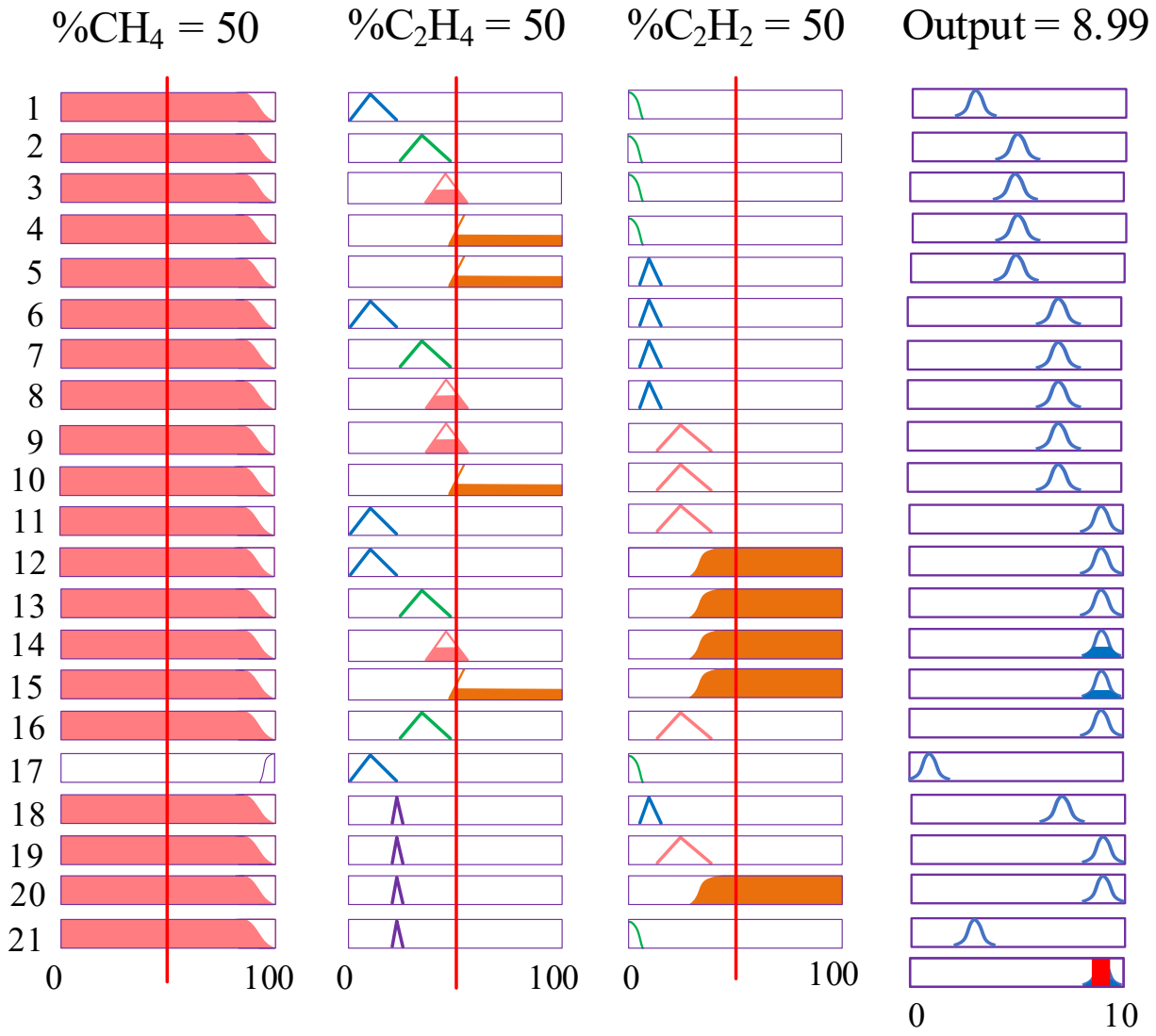

Fig. 5. FL—DTM system's rules.

## III. EXPERIMENTAL SETUP AND RESULTS

The DPFD method was tested using historical DGA datasets [11]. The system, integrating a preprocessing layer, fuzzy inference with 21 rules, and Duval triangle 1, showed improved diagnostic accuracy and reliability.

### A. Simulation Model using Matlab/Simulink Software

The model is simulated in Matlab/Simulink, as shown in Fig. 6, by incorporating all the steps illustrated in Fig. 2, including data preprocessing, fuzzification, and defuzzification, to display the results. The input data processing algorithms were implemented within Matlab function blocks, adhering to the algorithmic flowchart depicted in Fig. 3.

### B. Results and Discussion

To validate the proposed model, 12 random DGA samples ranging from no fault to severe fault (D) were tested using four diagnostic methods: DTM, DP—DTM, FL—DTM, and DPFD. The results, presented in Table II, demonstrate the accuracy of each method as follows: 4/12 for DTM, 7/12 for FL—DTM, 9/12 for DP—DTM, and 12/12 for DPFD. These results elucidate the efficacy and limitations of each approach. The conventional DTM and FL—DTM methods exhibited reduced performance with data outside the scope of the three primary input gases, particularly affecting diagnoses of PD, T1, and normal conditions (N). While DP—DTM addressed these limitations by rectifying specific deficiencies, it demonstrated inadequate performance in handling data near boundary regions effectively. The DPFD method exhibited superior performance, overcoming the challenges encountered by the other methods. Its capacity to handle diverse datasets and mitigate boundary—region issues underscores its robustness and reliability in fault diagnosis.

TABLE II. IMPROVED DIAGNOSTIC RESULTS FROM THE PROPOSED METHOD

| No. | Input Data | | | | | DTM | DP DTM | FL DTM | DPFD | ACT |
|---|---|---|---|---|---|---|---|---|---|---|
| | $H_2$ | $CH_4$ | $C_2H_6$ | $C_2H_4$ | $C_2H_2$ | | | | | |
| 1 | 6.5 | 7.2 | 0.8 | 1.6 | 0 | T1 | N | F2 | N | Normal |
| 2 | 18.9 | 2.9 | 0.4 | 2.3 | 0 | T2 | N | F3 | N | Normal |
| 3 | 166 | 21 | 38 | 6 | 0 | T2 | PD | F2 | F1 | PD |
| 4 | 183 | 6 | 0 | 5 | 0 | T2 | PD | F3 | F1 | PD |
| 5 | 11 | 46 | 155 | 18 | 0 | T2 | T1 | F3 | F2 | T1 |
| 6 | 29 | 71 | 158 | 20 | 0 | T2 | T2 | F2 | F2 | T1 |
| 7 | 400 | 940 | 210 | 820 | 24 | T2 | T2 | F3 | F3 | T2 |
| 8 | 16 | 73.3 | 113.5 | 194.8 | 0 | T3 | T3 | F3 | F3 | T3 |
| 9 | 7.4 | 19.8 | 66.1 | 2.7 | 4 | D1 | D1 | F4 | F4 | DT |
| 10 | 150 | 130 | 9 | 55 | 30 | D2 | D2 | F4 | F4 | DT |
| 11 | 85.2 | 19.7 | 2.6 | 34 | 32.1 | D2 | D2 | F5 | F5 | Arcing |
| 12 | 163 | 26 | 7 | 19 | 133 | D1 | D1 | F5 | F5 | Arcing |

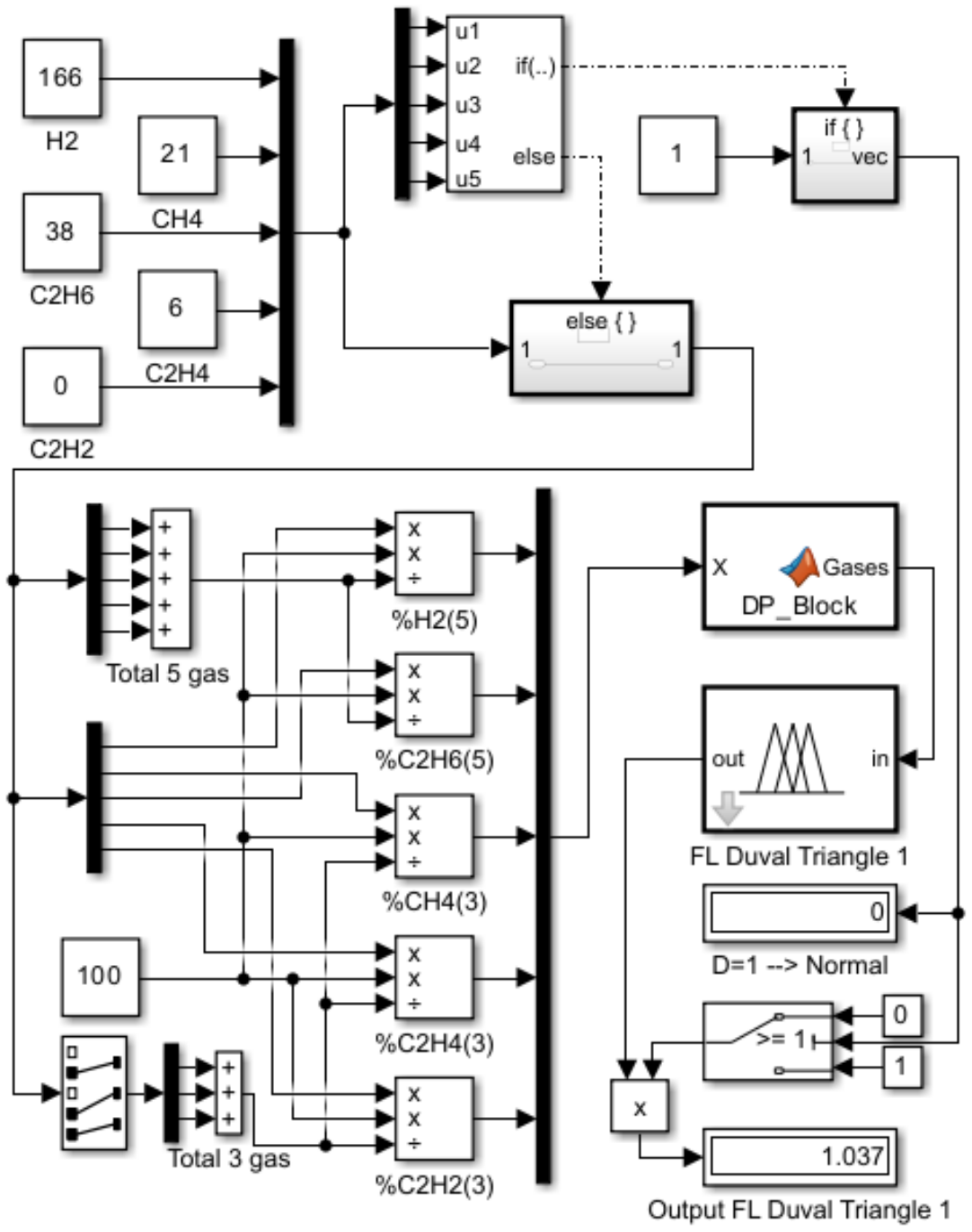

Fig. 6. Proposed system’s simulation on Matlab/Simulink.

In comparison to the work by [9], this study presents significant advancements in transformer fault diagnosis. Wani et al. proposed the fault interpretation matrix (FIM) to diagnose incipient transformer faults using DGA. Their approach augmented traditional methods such as Rogers' ratio, IEC ratio, and DTM with FL, achieving diagnostic accuracies of 69.57%, 70.91%, and 78.87%, respectively, as reported in Fig. 7. Despite these enhancements, the standalone fuzzy logic-based methods exhibited inconsistent sensitivity and reliability across fault types, necessitating the integration of results via the FIM to improve diagnostic consistency. The FIM achieved an overall accuracy of 86% when tested on 515 DGA samples. While this integration improved consistency, FIM demonstrated several limitations, including variability in sensitivity among methods, reliance on static rule-based prioritization, and challenges in diagnosing mixed or boundary fault cases.

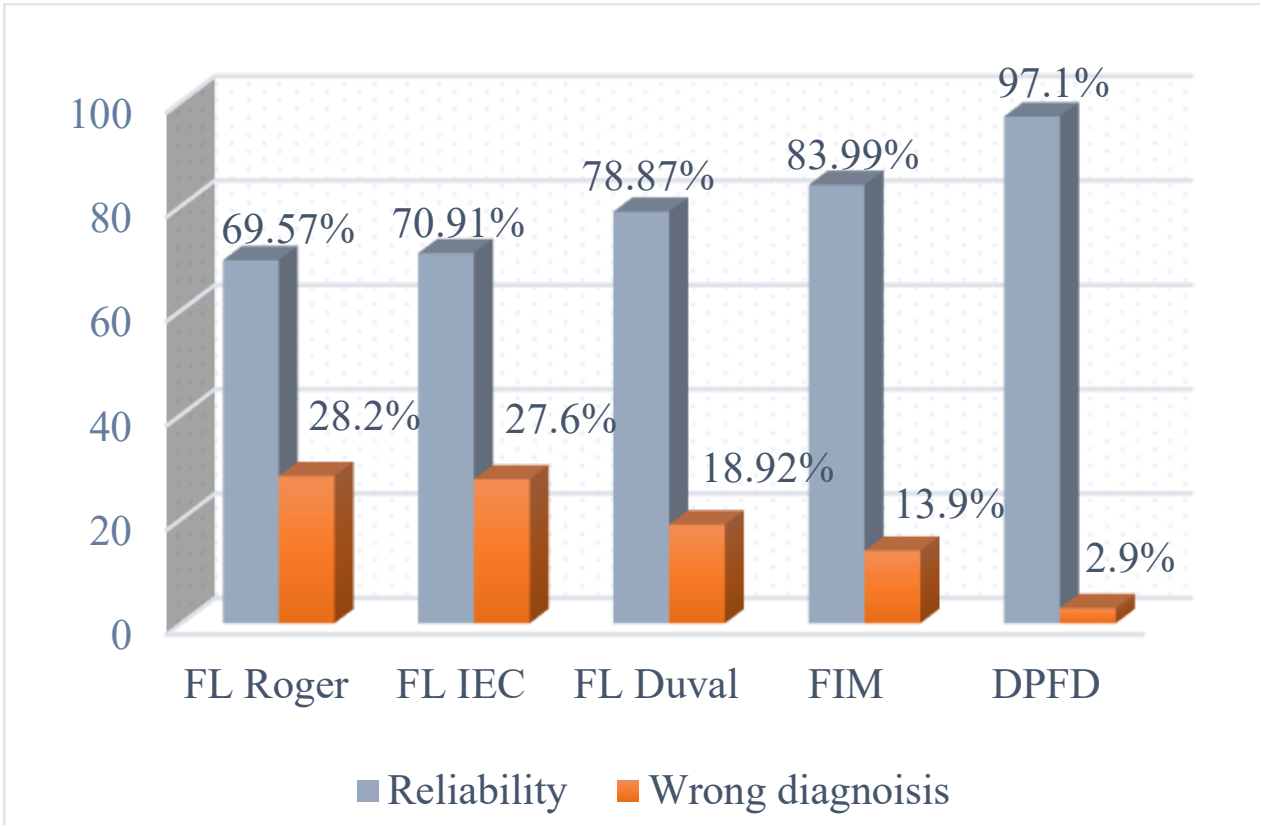

Fig. 7. Accuracy comparison between the proposed DPFD model and the FIM model, as presented in the study [9].

In contrast, the proposed DPFD model addresses these limitations and demonstrates superior diagnostic performance. Evaluated on a larger dataset of 758 real-world DGA samples [11], the DPFD model achieves an accuracy of 97.1%, representing a substantial improvement over the FIM's performance. This significant enhancement highlights the robustness and reliability of the DPFD model in managing diverse and complex datasets while delivering higher diagnostic precision.

By building upon the strengths of previous methodologies and incorporating novel preprocessing and diagnostic strategies, the DPFD model establishes itself as a state-of-the-art tool for practical transformer fault diagnosis and condition monitoring. This research underscores its potential to establish a new benchmark in the field of incipient fault detection.

## IV. CONCLUSION

The integration of fuzzy logic with the Duval triangle 1 method, enhanced by a robust data preprocessing layer, significantly advances the accuracy and reliability of transformer fault diagnostics. The proposed DPFD model effectively addresses the limitations of traditional approaches by incorporating optimized input data handling, resolving boundary ambiguities, and improving fault classification in diverse and complex datasets. Simulation results demonstrate the model’s exceptional performance, achieving high diagnostic accuracy across various fault scenarios, including those involving overlapping gas compositions and edge—case conditions. This enhancement underscores the importance of combining systematic data preprocessing with advanced fuzzy reasoning to create a comprehensive diagnostic framework. By bridging the gaps in existing methods and delivering consistent, precise outcomes, the DPFD model establishes a strong foundation for future innovations in transformer condition monitoring.

Future endeavors will focus on further refining preprocessing techniques and expanding the applicability of this approach to encompass a wider range of diagnostic challenges in power system reliability. Moreover, forthcoming research will explore the integration of multi-method DGA interpretation with advanced artificial intelligence algorithms, in conjunction with innovative machine learning techniques such as Quantum Machine Learning, to enhance fault diagnosis capabilities. These complementary strategies aim to significantly improve the accuracy and reliability of power transformer diagnostics.

## Acknowledgment

This work was supported by The University of Danang–University of Science and Technology, code number of Project: T2024-02-39.